\documentclass[aps,nofootinbib,floats,superscriptaddress]{revtex4-2}

\usepackage{graphicx}
\usepackage{epstopdf}
\usepackage{amssymb}
\usepackage{amsmath,bm}
\usepackage{psfrag}
\usepackage{epsfig}
\usepackage{float}
\usepackage{bm}
\usepackage{textcomp}
\usepackage{hyperref}

\begin{document}

\title{Insights into critical conditions for failure of neck-forming electromigrated nanowires}

\author{Mikhail Khenner\footnote{Corresponding
author. E-mail: mikhail.khenner@wku.edu.}}
\affiliation{Department of Mathematics, Western Kentucky University, Bowling Green, KY 42101, USA}
\affiliation{Applied Physics Institute, Western Kentucky University, Bowling Green, KY 42101, USA}

\begin{abstract}
\noindent
    
Long, electromigration current-heated monocrystalline nanowires are morphologically unstable, and they ultimately break into small 
segments via a pinchoff at the thin necks. This paper develops a physico-mathematical model and a thermal/stress analysis of the electromigrated surface-deposited nanowire, 
where the axial diameter dependence of the thermal conductivity and the electric resistivity is accounted for.
Using a geometric model of a single, thin, wire volume-conserving axisymmetric neck
we determine the critical applied voltage and the current density that 
are required to melt a neck of a given thickness, while the rest of the nanowire has a diameter implied by 
a volume conservation.
These quantities, as well as the total stress 
(the sum of the electromigration and thermal stresses) are presented as functions of the experiment design parameters. 
Results show match to a third-party experiments.


\end{abstract}

\date{\today}
\maketitle


\section{Introduction}
\label{Intro}

At elevated temperatures a volume-conserving surface diffusion, often assisted by a surface and/or 
bulk electromigration triggers a morphological Rayleigh-Plateau-type instability of surface deposited, 
long monocrystalline metallic nanowires produced by top-down lithography. 
An axisymmetric, varicose (sausage)-like deformation with a spacing that is equal to a wavelength of a morphological instability 
progresses through
formation of thin necks, and then a wire pinches off into multiple cylindrical segments \cite{XLL,LBPDVC,KTBECKN,NDPRC,ASF,SHCHDR,SCHD,BBSN}.
Electromigration accelerates the mass flow and thus speeds up a wire break-up. Also, a released Joule heat due to high current 
densities and the electromigration and thermal stresses build-up may result in a nanowire melting or breaking prematurely at 
thin necks \cite{PLAPM,TBKR,HCKMSK}. Quality nanocontacts formed by electromigrated nanogaps are desired for 
engineering and biomedical applications \cite{KAAC}.

\begin{figure}[H]
\vspace{-0.2cm}
\centering
\includegraphics[width=2.0in]{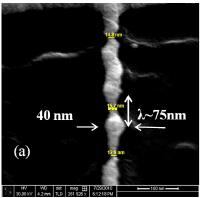}
\caption{Typical necking of a nanowire by Rayleigh-Plateau instability. 
(Reproduced from J.P. Naik, K. Das, P.D. Prewett, A.K. Raychaudhuri, and Y. Chen, ``Liquid-like instabilities in gold nanowires fabricated by focused ion beam
lithography", \textit{Appl. Phys. Lett.}$\;$ {\bf 101},  163108 (2012), with the permission of AIP Publishing.)
For time sequence of images showing a progression of necking see Figures 1 and 2 in Ref. \cite{XLL}.
}
\label{Fig0}
\end{figure}

A number of thermal models were published that address Joule heating of a cylindrical monocrystalline nanowire caused by electromigration 
current \cite{KSL,HJFSS,WC,WHN,WB,Durkan}. These models assume a constant nanowire diameter along the entire length 
of a nanowire
and a fixed (i.e., a temperature and a diameter-independent) physical 
parameters, such as the thermal conductivity and the electrical resistivity. 
(The notable exception is Ref. \cite{WC}, where the impacts of nanoconstrictions of various geometries on the temperature rise is 
studied.)
Moreover, among these models only one, Ref. \cite{Durkan}, provides the full analytical and easy to follow calculation of the 
wire temperature and stresses, which may be helpful in interpretation of results from experiment. 
  
When formulating a thermal/stress model for electromigrated monocrystalline nanowire, it is important to recognize that 
the thermal conductivity and the electric resistivity of a wire significantly 
deviate from the bulk values due to electron scattering at the surface, which intensifies as the wire 
diameter approaches the electron mean free path (MFP) \cite{Kasap,JBT}. These deviations are more drastic at the 
neck locations and they would therefore significantly impact the temperature and the stress fields within a wire.   
Therefore the goal of this paper is to propose a thermal/stress model for a cylindrical nanowire on a substrate, based on a classical heat conduction, 
that incorporates these diameter-dependent properties, and assess how they impact the local temperature and stress at the 
single, static neck, whose thickness is the input parameter. 
We present a semi-analytical model that is transparently grounded in the basic physics of a 
current at nanoscale \cite{Durkan} and that allows to determine the critical
applied voltage, current density, and stress at a wire melting point in a vicinity of a pinchoff, as functions of the
easy-to-control geometry parameters, such as a wire radius, length, etc. 
Our model departs from the base thermal problem setups in Refs. \cite{HJFSS,Durkan} and enriches them with a diameter-dependent 
wire morphology and a physics stemming from the diameter dependence of the material properties. 
The diameter dependence originates from a volume-conserving wire deformation due to a morphological instability 
that is triggered by surface diffusion. In future work, the model can be extended to account for the impacts 
of multiple thinning necks spaced along a wire with a wavelength of the Rayleigh-Plateau instability, i.e. in this case, a most dangerous mode of a 
linear instability of the axisymmetric surface diffusion partial differential equation (PDE) modeling evolution of a wire morphology
\cite{CFM,BBW}. Such consideration requires a full numerical treatment and is best done after the case of a single static neck is  
understood. The latter is the goal of this paper. Additional information may be found in Appendix A.

A phenomenological model of electromigration nanowire failure was published \cite{BUS}. It provides a moderately good fit 
of the critical failure current as function of the initial wire radius, however (i) the derivation assumes a nonzero constant 
length cylindrical neck, which is rare in experiment, (ii) heat and stress problems are not part of the model, thus the impacts of 
Joule heat and the thermal and electromigration stresses on  the critical failure current are not accounted for. 
Also that model can't be refined or improved with ease as it is reliant on a special fit-based process that is underlined 
by a particular physics. Our baseline continuum model is currently applicable to single-crystal wires, but it offers apparent and transparent 
pathways for inclusion of a secondary physical effects that manifest in polycrystal wires, 
such as contributions to the thermal conductivity and electrical resistivity from the electrons scattering at 
the grain boundaries \cite{Hussein,ME,L,BA}.

The structure of the paper is as follows. 
First, we adapt the third-party model of a wire radius-dependent thermal conductivity and electric 
resistivity \cite{SN,XJJ} to a wire with a single axisymmetric neck in the middle, which results in a semi-analytical formulas for these quantities 
that show the dependence on the axial coordinate and on the local wire radius, thereby providing a realistic distributions 
in a wire that may be arbitrarily close to a pinchoff.  Second, we calculate the electric potential, the current density, and
the electromigration stress in a wire, provided the applied voltage to the ends of a wire. 
Third, we formulate the heat conduction boundary value problem (BVP) in the steady-state approximation, where a Joule heat source is 
due to electromigration current and the thermal conductivity and the electric 
resistivity are axially and radially non-uniform as we determined. 
Computed solution of the BVP allows to determine the critical applied voltage and the current density that would melt a 
neck. Alongside, the total stress (electromigration and thermal) in the neck is found. Last, we compare 
results of the modeling to data from a third-party experiments. Note: DFT methods are well known 
for probing tensile strengths in materials. For instance, DFT calculations were used 
to give very accurate stress/strain curves of materials \cite{IZW,NHN}.

\section{The Model}

\begin{figure}[H]
\vspace{-0.2cm}
\centering
\includegraphics[width=3.0in]{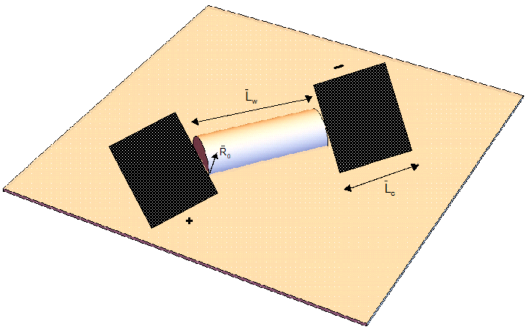}
\caption{Schematic geometry of a wire, a contacts, and a substrate (not to scale). 
}
\label{Fig1}
\end{figure}

Considered is a cylindrical 
metallic wire 
on an electrically insulated poorly wetting substrate (i.e., a wire/substrate contact angle is large), 
with a massive contacts attached to its ends, see Fig. \ref{Fig1}. 
A voltage difference 
$\Delta \bar V$ 
is applied to the contacts.
The wire axial variable is $\bar y$. The wire extends from $\bar y=0$ to $\bar y = \bar L_w$, the left contact extends from 
$\bar y = -\bar L_c$ to $\bar y=0$, the right contact extends from $\bar y = \bar L_w$ to $\bar y = \bar L_w+\bar L_c$. 
The free ends of the contacts are at the ambient temperature $\bar T_a$, and we adopt $\bar L_c=4 \bar L_w$. 
\emph{Notice that dimensional, or physical, quantities hereafter are marked by an overbar. } 

Computations will be done for a gold wire adorned with a copper contacts, on SiO$_2$ substrate, with the understanding that 
a system comprising of a wire and contacts prepared from other metals 
on a different 
substrate can be modeled  
by selecting values of the following physical parameters: the bulk thermal conductivities of a wire, a contacts, 
and a substrate $\bar k^{(w)}_b$, $\bar k^{(c)}_b$, $\bar k^{(s)}_b$, respectively, MFP $\bar \lambda$, a wire and a contact specific heat capacity $\bar c_w$ and $\bar c_c$, 
a wire and a contact mass density $\bar \chi_w$ and $\bar \chi_c$, the Young's modulus $\bar B_w$ of a wire,
and the bulk electric resistivity of a wire
$\bar \rho^{(w)}_b$. The latter value follows from the Wiedemann-Franz law \cite{Kasap}, $\bar \rho^{(w)}_b= \bar L_z \bar T/\bar k^{(w)}_b$, 
where $\bar L_z=2.45\times 10^{-8}$ W$\Omega$/K$^2$ is Lorenz number. Note that adopting $\bar L_z$ 
in the free-electron bulk limit is justified by the elevated temperature of the wire, 
which uplifts the depressed value due to nanoscale dimensions. 
In addition, values are required for: a wire radius $\bar R_0$ and its length $\bar L_w$, 
a thickness $\bar d_c$ of a contacts, a thickness $\bar d_s$ of a substrate, a voltage difference $\Delta \bar V$, the effective charge $\bar q$,
the atomic volume $\bar \omega_w$ of a wire, the temperature coefficient of a wire electric resistivity $\bar \beta_w$,
the ambient temperature $\bar T_a$, the wire melting temperature $\bar T_{melt}$, the difference $\bar \alpha_{ws}$ in the thermal expansion 
coefficients of a wire and a substrate,
and a specularity parameter $0< \epsilon\le 1$ of a wire.
Metals such as bismuth, where phonon contributions to thermal transport are significant  \cite{PDBA,TLRB},
are not covered by the model.
Table \ref{T1} shows values of fixed parameters from the above list at $\bar T_a=300$ K. 
Variable parameters are $\bar R_0$, $\bar L_w$, 
$\bar d_s$, $\bar d_c$, and $\Delta \bar V$. The most sensitive quantity, $\bar R_0$, will be varied from a value that is 
slightly smaller than MFP to a value that is two times larger than MFP. 

Due to abundance of physical parameters, we present the bulk of the formulation in a dimensionless form. 
All lengths are made dimensionless by a wire radius $\bar R_0$. Also, let a characteristic time scale be $\bar t_{scale}$ 
Thermal conductivity and the electrical resistivity are scaled by the bulk values $\bar k^{(w)}_b$ and $\bar \rho^{(w)}_b$, respectively. 
In the following, \emph{the dimensionless quantities are lacking an overbar}. 
Results will be presented for 
the physical quantities in order to facilitate a comparison to experiment. Note: $\bar t_{scale}$ enters the definitions of the dimensionless parameters, but its value is not needed for a 
computation, since due to a steady-state formulation it cancels from the thermal problem Eqs. (\ref{Teq1_adim})-(\ref{Tsystem5}).

To begin, equations of the steady-state heat conduction 
are the primary physical equations of the model. These equations follow from the time-dependent PDEs:
\begin{eqnarray}
\bar c_w\bar \chi_w \frac{\partial \bar T_w}{\partial \bar t}&=&\frac{\partial}{\partial \bar y}\left[\bar k_w(\bar y) \frac{\partial \bar T_w}{\partial \bar y}\right]-\frac{\bar k_s}{\bar R_0 \bar d_s}\left(\bar T_w-\bar T_a\right)+\bar J_w(\bar y)^2 \bar \rho_w(\bar y),\quad 0\leq \bar y\leq \bar L_w \label{Teqs_dim1}\\
\bar c_c\bar \chi_c \frac{\partial \bar T_c}{\partial \bar t}&=&\bar k_c\frac{\partial^2 \bar T_c}{\partial \bar y^2}-\frac{\bar k_s}{\bar d_c \bar d_s}\left(\bar T_c-\bar T_a\right),\quad -\bar L_c\leq \bar y\leq 0\; \cup\; \bar L_w\leq \bar y\leq \bar L_w+\bar L_c. \label{Teqs_dim2}
\end{eqnarray}
where $\bar T_w$ is a wire temperature and $\bar T_c$ is a left or a right contact temperature. 
We ultimately compute the steady-state dimensionless forms of Eqs. (\ref{Teqs_dim1}) and (\ref{Teqs_dim2}), subject to   
appropriate dimensionless boundary conditions
(see Eqs. (\ref{Teq1_adim})-(\ref{Tsystem5}) in Sec. \ref{ThProb}). In Eqs. (\ref{Teqs_dim1}) and (\ref{Teqs_dim2})
the second term on the right-hand side of either equation describes the heat loss into a substrate, and the third term on the right-hand side of 
Eq. (\ref{Teqs_dim1}) describes a wire heating by 
the electromigration current. Steady-state forms of Eqs. (\ref{Teqs_dim1}) and (\ref{Teqs_dim2}) reduce to the formulation in 
\cite{HJFSS} when the thermal conductivity $\bar k_w$ and the electrical resistivity $\bar \rho_w$ are equal to their bulk 
values and the current density $\bar J_w$ is an input characteristic value $2\times 10^{12}$ A/m$^2$. Steady-state forms of 
Eqs. (\ref{Teqs_dim1}) and (\ref{Teqs_dim2}) also reduce to the formulation in 
\cite{Durkan} when $\bar k_w$ is a constant value that was scaled by a constant factor from the bulk value  
(which assumes a wire that is uniformly thin along its length), $\bar \rho_w$ is equal to the bulk value, 
and $\bar J_w$ is a certain input constant value.

In our model, a dependence of $\bar k_w$, $\bar \rho_w$, and $\bar J_w$
on the axial variable stems from the localized deviations of $\bar k_w$ and $\bar \rho_w$ from the constant values 
(which are not equal to the bulk values), that these quantities 
would have for a thin, undeformed wire of a given radius $\bar R_0$ along its length. These localized deviations are emerging due to a localized 
neck-forming deformation of a wire, see Appendix \ref{PGeom}. In section \ref{ConductANDResist} we first introduce and 
illustrate the dependence of $\bar k_w$ and $\bar \rho_w$ on a wire radius, next, for a wire with a single neck we do the same 
for the ensuing axial variation, and then in section \ref{DerivedQuantities} we proceed to the analytical solutions of the electric field, electrical potential, 
and the electromigration stress problems. Next, the thermal BVP is solved numerically to 
determined the neck temperature and the associated thermal stress (section \ref{ThProb}). Finally, we re-address the numerical solution of the thermal BVP
and extract the critical applied voltage, current density and the total stress at the neck melting point (section \ref{Results}).

\subsection{Thermal conductivity and electric resistivity for a pre-pinchoff wire}
\label{ConductANDResist}

The effect of radial thickness on the thermal conductivity and the electric resistivity of a thin, monocrystalline, and defect-free 
cylindrical metallic wire was investigated in Refs. \cite{SN,XJJ} by considering free electron transport 
in the axial temperature gradient using the linear Boltzmann equation in the relaxation time approximation (i.e., in the steady-state).
The Boltzmann equation is derived assuming that the equilibrium distribution function for the electrons is given by the Fermi-Dirac 
distribution. 
These authors found that for the radial thickness of the order of MFP 
$\bar \lambda$, boundary scattering of electrons 
plays a significant role. 
When a wire makes a large contact angle with a substrate the contact area is small, and for such wire a value 
of a specularity parameter $\epsilon$ does not deviate significantly from the one for a free-standing cylindrical wire. 
(For instance, due to poor wettability the equilibrium contact angle of Au nanoparticles on SiO$_2$ is 120$^\circ$-145$^\circ$ \cite{LDGO}.) 
Thus we are using the approximation of a free-standing cylindrical wire and directly apply the result from Ref. \cite{XJJ} to a uniformly thinned wire 
(i.e., along the entire length $L_w$) of a radius $0<r\le 1+\delta(d)$, where $\delta(d)$ follows from volume conservation 
and is defined in Appendix \ref{PGeom}: 
\begin{eqnarray}
  k_w(r) &=& 1-\frac{12}{\pi}\left(1-\epsilon^2\right)S(r),\label{kw}\\
  \rho_w(r) &=& \frac{1}{  k_w(r)}, \label{rhow}\\
S(r) &=& \sum_{j=1}^{\infty} j \epsilon^{j-1}\int_0^1 \sqrt{1-x^2}\ dx \int_0^{\pi/2} \exp{\left(-jr\frac{\bar R_0}{\bar \lambda} \frac{x}{\sin{t}}\right)}\cos^2{t}\sin{t}\ dt.\label{Sum}
\end{eqnarray}

In Refs. \cite{SN,XJJ} the dimensional forms of equations (\ref{kw})-(\ref{Sum}) result by considering a thin wire 
possessing a thermal gradient in the axial direction. Thermal conductivity is defined as emerging from a thermal gradient 
in the absence of an electrical current. In order to
maintain zero electrical current, the electric field develops in the axial direction
to counteract the thermally induced diffusion of electrons. The authors of Refs. \cite{SN,XJJ} first derive the
probability density function for electrons in a thermal gradient with size constraints due to a wire geometry. 
Next, using the fact that the electrical current density in this case is zero, an expression for the axial 
component of the electric field is determined. This expression is then used to evaluate
the heat flux in the axial direction, from which the thermal conductivity (\ref{kw}), (\ref{Sum}) follows.

The integrals in Eq. (\ref{Sum}) are due to integration over a wire volume element in cylindrical coordinates.
Notice that for elastic or specular surface scattering, $\epsilon=1$, the dimensionless  
thermal conductivity $k_w(r)=1$, i.e. the physical thermal conductivity is equal to the bulk value $\bar k_b^{(w)}$ at any physical 
radius $\bar R_0$. In this case, via the Wiedemann-Franz law, Eq. (\ref{rhow}), the electric resistivity also is equal to the 
bulk value $\bar \rho_b^{(w)}$ at any radius. 
The double integral in Eq. (\ref{Sum}) will be evaluated numerically. 
The rate of convergence of the infinite series $S(r)$ decreases fast as the specularity parameter $\epsilon$ decreases from 1. 
Fortunately, for gold and other noble metals $\epsilon\sim 0.9\div 0.95$. By trial and error, for $0.6\le \epsilon\le 1$ it is 
sufficient to truncate the series after 250 terms were computed. 
This ensures that the error of computing $S(r)$ does not exceed 1\%. 

\begin{figure}[H]
\vspace{-0.2cm}
\centering
\includegraphics[width=5.75in]{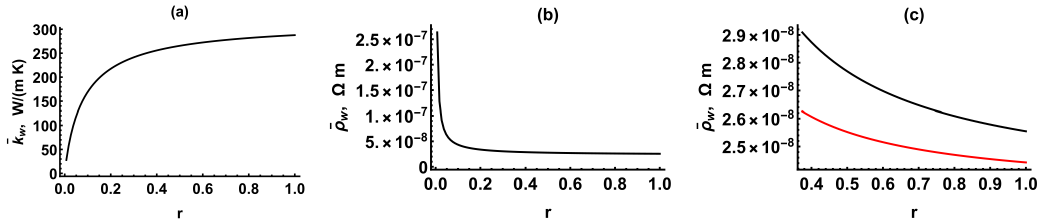}
\caption{Example (a) thermal conductivity and (b) electric resistivity vs. the dimensionless wire radius for uniformly 
thinning wire absent a slit (neck). 
(c) Electric resistivity from (b) and the simplified Fuchs-Sondheimer equation (red curve).
$\bar R_0 = 32$ nm. 
}
\label{Fig3}
\end{figure}

\begin{figure}[H]
\vspace{-0.2cm}
\centering
\includegraphics[width=5.0in]{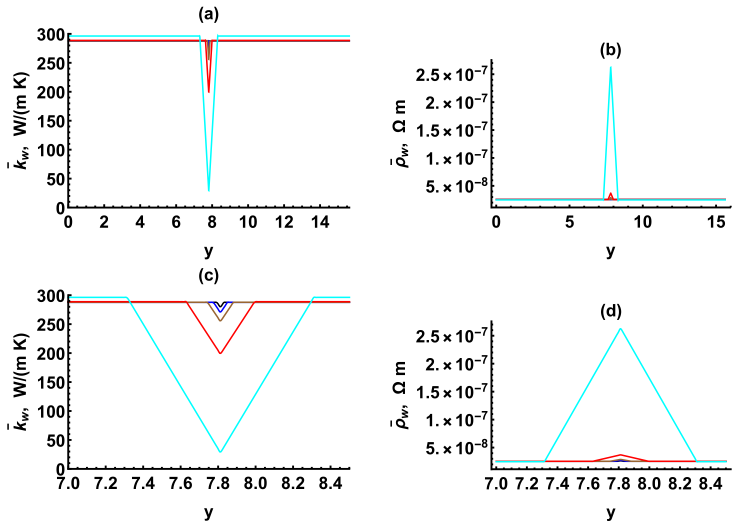}
\caption{Example profiles along a wire axis of (a) thermal conductivity and (b) electric resistivity, for a wire with a 
deepening axisymmetric slit, Eq. (\ref{rVpreserve}), at the center. 
(c) and (d) show zoom view. Black, blue, brown, red, cyan lines: $d=0.27,\ 0.44,\ 0.61,\ 0.85,\ 0.982$, respectively. 
Black, blue, brown, and red profiles correspond to the same colored slit profiles in Fig. \ref{Fig2}. 
$\bar R_0 = 32$ nm, $\bar L_w=500$ nm. 
}
\label{Fig4}
\end{figure}

Fig. (\ref{Fig3}) shows the example plots of the physical thermal conductivity and the electric 
resistivity functions $\bar k_w(r)=\bar k^{(w)}_b k_w(r)$ and $\bar \rho_w(r)=\bar \rho^{(w)}_b\rho_w(r)$, respectively, for a wire 
that is thinning uniformly 
along its length in the absence of a slit (neck), until the radius is near zero.
(For Figures \ref{Fig3}-\ref{Fig5} the dimensionless wire radius $r$ or the dimensionless axial coordinate $y$ plotted on the horizontal 
axis translate to the dimensional value when multiplied by $\bar R_0$ shown in a caption.)  
The maximum values in Figures \ref{Fig3}(a,b) are $\bar k_w(1)=287.69$ W/(m K), $\bar \rho_w(0.018)=2.63\times 10^{-7}$ $\Omega$ m,
whereas the minimum values are $\bar k_w(0.018) =27.89$ W/(m K), 
$\bar \rho_w(1)=2.55\times 10^{-8}$ $\Omega$ m, where 0.018 is the smallest neck thickness adopted (see Appendix A). Comparing these values to the bulk values (Table \ref{T1}) shows that the thermal conductivity 
of extremely thin wire decreases 11.3 times from the bulk value, and the electric resistivity increases 11.3 times from the 
bulk value. Fits to the curves in Figures \ref{Fig3}(a,b) are shown in Appendix B.
%
%
Also, in Fig. \ref{Fig3}(c) the red curve shows for comparison the simplified Fuchs-Sondheimer equation 
\begin{equation}
\bar \rho_w(r) = \bar \rho^{(w)}_b\left[1+\frac{3}{8}\frac{\bar \lambda}{\bar R_0}\frac{1-\epsilon}{r}\right], 
\end{equation}
which is valid down to $r=0.375$ at $\bar R_0=32$ nm \cite{Kasap}.
Simplified Fuchs-Sondheimer equation on the (rather short) interval of its validity slightly 
underestimates the rise of the electric resistivity from the bulk value as the wire is thinned, however, 
if the trend is extrapolated to smaller $r$ (thinner wire), it can be seen that the simplified Fuchs-Sondheimer equation 
significantly underestimates the rise of the resistivity. 

%


As described in Appendix A, a pre-pinchoff wire morphology is modeled as the wire volume-conserving slit, $r(y;d)$, where $d$ is slit 
depth.
The slit is at the middle of the wire, i.e. at $y=L_w/2$.
The neck thickness is $1-d$ and the wire thickness away from the neck is $1+\delta(d)$. 
Similar bowtie nanoconstriction geometry (but without a volume conservation requirement) has been used in Refs. \cite{XLL,TBKR,HCKMSK,WC} to study a planar nanostructure 
heating, where a nanoconstriction is in the plane of a thin film. For a pinching wire on a substrate, only ``one-half" of a ``bowtie" is needed,
see Fig. \ref{Fig2}(a) in Appendix A.

Using computed values of $k_w$ and $\rho_w$ at $r=1+\delta(d)$ and $r=1-d$ for a chosen non-zero $d$, 
the dimensionless thermal conductivity and the electric resistivity  
can be fitted to the slit profile. This yields the functions $\mathcal{  K}_w(y;d)$ and 
$\mathcal{  R}_w(y;d)$  of the axial coordinate $y$.     
Examples of the corresponding physical quantities $\bar k_w(y;d)=\bar k^{(w)}_b \mathcal{  K}_w(y;d)$ and 
$\bar \rho_w(y;d)=\bar \rho^{(w)}_b \mathcal{  R}_w(y;d)$ are shown in Fig. \ref{Fig4}. 
Fig. \ref{Fig4}(a) shows that the thermal conductivity at the tip of the slit, i.e. at the neck drops at fast increasing rate as 
the neck thickness decreases, following the fast increasing curve slope in Fig. \ref{Fig3}(a) as $r$ tends to zero.
Conversely, in Fig. \ref{Fig4}(b) the electric resistivity at the neck rises at fast increasing rate as 
the neck thickness decreases, also following the fast increasing curve slope in Fig. \ref{Fig3}(b) as $r$ tends to zero.

\subsection{Solutions for the current density, the electric field, the electric potential, and the electromigration stress}
\label{DerivedQuantities}

Current density, given by Ohm's law
\begin{equation}
J_w(y)=\frac{  E_w(y)}{\mathcal{  R}_w(y;d)}\label{currentDens}
\end{equation}
(where $1/\mathcal{  R}_w(y;d)$ is the electric conductivity and the electric field $E_w(y)=-\phi_w'(y)$) satisfies the continuity equation $J'_w(y)=0$, therefore
the electric potential $  \phi_w(y)$ is determined by solving the BVP 
\begin{equation}
\frac{d}{dy}\left(\frac{  \phi_w'(y)}{\mathcal{  R}_w(y;d)}\right)=0,\quad   \phi_w(0)=1/2,\;   \phi_w(L_w)=-1/2.\label{phi_eq}
\end{equation}
Solution reads
\begin{equation}
  \phi_w(y)=\frac{F\left(L_w\right)-F(y)}{F\left(L_w\right)-F(0)}-\frac{1}{2},\; 
F(y)\equiv \int \mathcal{  R}_w(y;d) dy;\quad \bar \phi_w(y)=\Delta \bar V \phi_w(y).  \label{phi_sol}
\end{equation}
(To simplify writing hereafter in this section we omit the parameter $d$ from all derived functions, 
except the "generator" functions $\mathcal{  R}_w(y;d)$ and $\mathcal{  K}_w(y;d)$, i.e. $J_w(y)\equiv J_w(y;d)$, etc.)
Then the electric field is
\begin{equation}
  E_w(y)= -  \phi'_w(y)= \frac{\mathcal{  R}_w(y;d)}{F\left(L_w\right)-F(0)};\quad \bar E_w(y) = \frac{\Delta \bar V}{\bar L_w}E_w(y).  \label{elfield}
\end{equation}

Electromigration stress is determined by solving BVP \cite{Durkan}
\begin{equation}
\frac{d}{dy}\left[\sigma'_w(y)+G E_w(y)\right]=0,\quad \sigma_w(0)=0,\; \sigma'_w(L_w)=0. \label{electrostress_eq}
\end{equation}
Here $G=\Delta \bar V \bar q \bar R_0/\bar B_w \bar \omega_w \bar L_w$.
Substituting Eq. (\ref{elfield}), the solution reads
\begin{equation}
\sigma_w(y)=\frac{G}{F\left(L_w\right)-F(0)}\left[F(0)-F(y)+\mathcal{  R}_w\left(L_w;d\right)y\right];\quad \bar \sigma_w(y)=\bar B_w \sigma_w(y). \label{electrostress}
\end{equation}

\subsection{Thermal conduction problem and the example solutions}
\label{ThProb}

Joule's heat production in a wire is proportional to $J_w(y)^2 \mathcal{  R}_w(y;d)$.  
Substituting Eqs. (\ref{currentDens}) and (\ref{elfield}) gives
\begin{equation}
  J_w(y)^2 \mathcal{  R}_w(y;d)=
\frac{\mathcal{  R}_w(y;d)}{\left(F\left(L_w\right)-F(0)\right)^2}. \label{heatterm}
\end{equation}

This enables us to state the system of a steady-state heat equations for a wire and two contacts:
\begin{eqnarray}
D_T^{(w)}\frac{d}{dy}\left[\mathcal{  K}_w(y;d)\frac{d \bar T_w}{dy}\right]-h_w^{(s)}\left(\bar T_w-\bar T_a\right)+
Q_0\frac{\mathcal{  R}_w(y;d)}{\left(F\left(L_w\right)-F(0)\right)^2}\left[1+\bar \beta_w \left(\bar T_w-\bar T_a\right)\right]&=&0,
\quad 0\leq y\leq L_w \label{Teq1_adim}\\
D_T^{(c)}\frac{d^2 \bar T_c^{(\ell)}}{dy^2}-h_c^{(s)}\left(\bar T_c^{(\ell)}-\bar T_a \right)&=&0,\quad -L_c\leq y\leq 0 \label{Teq2_adim} \\
D_T^{(c)}\frac{d^2 \bar T_c^{(r)}}{dy^2}-h_c^{(s)}\left(\bar T_c^{(r)}-\bar T_a\right)&=&0,\quad L_w\leq y\leq L_w+L_c \label{Teq3_adim}
\end{eqnarray}
where $D_T^{(w)}=\bar k^{(w)}_b \bar t_{scale}/\bar c_w \bar \chi_w \bar R_0^2$ is a wire thermal diffusivity, 
$h_w^{(s)}=\bar k^{(s)}_b \bar t_{scale}/\bar c_w \bar \chi_w \bar R_0 \bar d_s$ a heat loss from a wire into a substrate,
$Q_0=\Delta \bar V^2 \bar t_{scale} \bar R_0/\bar \lambda \bar c_w \bar \chi_w \bar \rho_b^{(w)} \bar L_w^2$ the amplitude of 
a heat production in a wire, 
$h_c^{(s)}=\bar k^{(s)}_b \bar t_{scale} /\bar c_c \bar \chi_c \bar d_c \bar d_s$ a heat loss from a contact into a substrate, and
$D_T^{(c)}=\bar k^{(c)}_b \bar t_{scale}/\bar c_c \bar \chi_c \bar R_0^2$ a contact thermal diffusivity. 
Notice that the standard form of the electric resistivity dependence on the temperature is accounted for by the factor 
$1+\bar \beta_w \left(\bar T_w-\bar T_a\right)$ in the heat production term in Eq. (\ref{Teq1_adim}). 
Such linear dependence of the resistivity on $\bar T$ is typical of all noble metals at temperatures higher than 150 K \cite{CLXLW}.  
Due to
dependence of the resistivity $\mathcal{  R}_w(y;d)$ and the conductivity $\mathcal{  K}_w(y;d)$ on the slit depth $d$, 
$\bar T_w(y)$ also depends on $d$ - which we again omit from the notation in this section.

The system (\ref{Teq1_adim})-(\ref{Teq3_adim}) is subject to the following boundary conditions: 
\begin{eqnarray}
\bar T_w(0)&=&\bar T_c^{(\ell)}(0),  \label{Tsystem1} \\
\bar T_w\left(L_w\right)&=&\bar T_c^{(r)}\left(L_w\right),  \label{Tsystem2} \\
D_T^{(w)} \mathcal{  K}_w(0;d) \frac{d \bar T_w}{dy}(0)&=&D_T^{(c)}\frac{d\bar T_c^{(\ell)}}{dy}(0),  \label{Tsystem3} \\
D_T^{(w)} \mathcal{  K}_w\left(L_w;d\right)\frac{d T_w}{dy}\left(L_w\right)&=&D_T^{(c)}\frac{d\bar T_c^{(r)}}{dy}\left(L_w\right),  \label{Tsystem4} \\
\bar T_c^{(\ell)}\left(-L_c\right)=\bar T_c^{(r)}\left(L_w+L_c\right)&=&\bar T_a. \label{Tsystem5}
\end{eqnarray}
Boundary conditions (\ref{Tsystem1})-(\ref{Tsystem4}) ensure the continuity 
of the temperature and the heat flux at the wire-contact junctions. 
At the left-hand sides of Eqs. (\ref{Tsystem3}) and (\ref{Tsystem4}) the derivative of the heat flux was simplified due 
to $\mathcal{  K}_w(y;d)=const.$ away from the neck (see Fig. \ref{Fig4}(a)). 
Eqs. (\ref{Teq1_adim})-(\ref{Tsystem5}) constitute a linear BVP. 

BVP (\ref{Teq1_adim})-(\ref{Tsystem5}) is solved in Mathematica\textsuperscript{\tiny\textregistered} using 
\textsf{NDSolve[}$\ast$\textsf{, Method}$\rightarrow$\textsf{``Chasing"]}, where \textsf{``Chasing"} is the option for the 
Shooting method \cite{Shoot}. 
Using that solution the thermal stress arising from the difference of the thermal expansion coefficients is determined as \cite{Durkan}:
\begin{equation}
\bar \tau_w(y) = -3 \bar \alpha_{ws} \bar B_w (\bar T_w(y) - \bar T_a).
\label{thermalstr}
\end{equation}
%
Due to the difference of the thermal expansion coefficients the hotter segments of a wire experience greater thermomechanical 
compressive stresses. Also, thermal stress typically produces defects, such as microvoids, which may accelerate the electromigration 
\cite{LK}. Microvoids (vacancies) are not yet accounted for in our baseline model.

\begin{figure}[H]
\vspace{-0.2cm}
\centering
\includegraphics[width=5.75in]{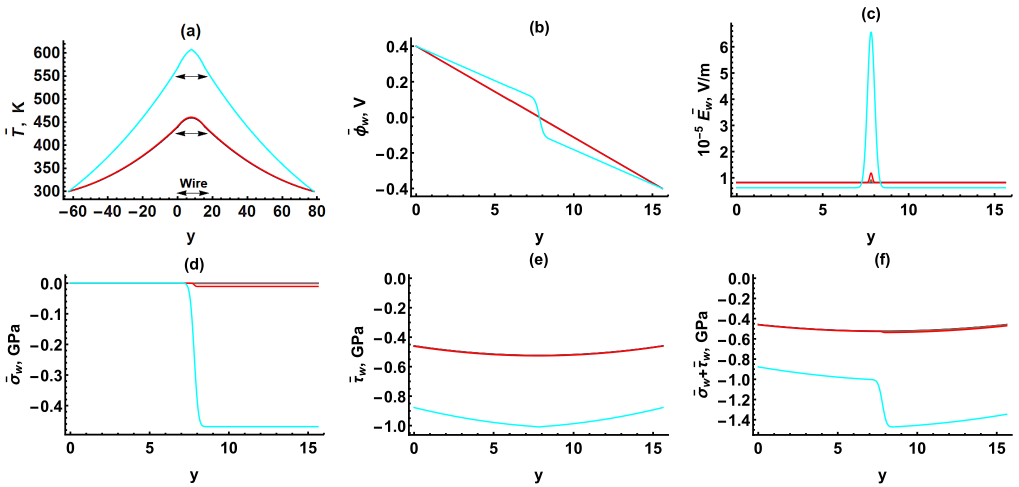}
\caption{Example spatial profiles along a wire axis of (a) the temperature, (b) the electric potential, (c) the electric field, (d) 
the electromigration stress, 
(e) the thermal stress, and (f) the total stress (electromigration plus thermal), for a wire with a 
deepening axisymmetric slit, Eq. (\ref{rVpreserve}), at the center.
Black, blue, brown, red, cyan lines: $d=0.27,\ 0.44,\ 0.61,\ 0.85,\ 0.982$, respectively. 
Black, blue, brown, and red profiles correspond to the same colored slit profiles in Fig. \ref{Fig2}. 
$\bar R_0 = 32$ nm, $\bar L_w=500$ nm, 
$\Delta \bar V = 0.8$ V, $\bar d_s= 300$ nm, $\bar d_c= 20$ nm.
}
\label{Fig5}
\end{figure}

Fig. \ref{Fig5}(a) shows the example temperature 
profiles, whereas Figures \ref{Fig5}(b-f) show the solutions for other quantities of interest, Eqs. (\ref{phi_sol}), (\ref{elfield}), 
(\ref{electrostress}), (\ref{thermalstr}), and the total stress. It can be seen that all quantities respond in abrupt fashion to 
decreasing the neck thickness: there is virtually no changes for $d$ increasing from 0 (no neck) to 0.85, and steep changes for 
$d$ increasing above 0.85. This behavior again reflects the fast increasing rates of change of $\bar k_w$ and $\bar \rho_w$ 
(Figures \ref{Fig3} and \ref{Fig4}) as $r\rightarrow 0$. Neck temperature in particular rises nearly 200K as the neck thickness
decreases from 0.15 to 0.018, while for the neck thicker than 0.15 the changes in the temperature are negligible. 
Neck temperature profile at the smallest neck thickness 0.018 shows a sharp spike at a magnification that is similar to the 
one computed in Ref. \cite{WC} for a bowtie wire nanoconstriction. Such spiked profiles do not emerge for exactly cylindrical 
nanowires or for nanowires that are smoothly deformed \cite{WC,HJFSS,Durkan}.
The total stress
increases 350\% to $1\div 1.4$ GPa.  This range is close to the experimentally measured yield strength 1 GPa for compressively 
stressed monocrystalline nanowire of 30 nm radius \cite{DD1,DD2,CM}.

\section{Computation of the conditions for a wire failure}
\label{Results}

In this section we determine the critical values of the applied voltage $\Delta \bar V_m$, the current density $\bar J_m$, and the total 
stress $\bar \Sigma_m$ (here, the subscript ``m" stands for ``maximum") for a pre-pinchoff wire, as functions of the key geometry parameters that are easy to control 
in experiment: the wire radius, 
the wire length, the substrate thickness, and the contact thickness. 
We define a critical value as the one that emerges when the temperature of the thinnest neck $r_{min}=0.018$
equals the melting temperature, that is $\bar T_w\left(\bar L_w/2;0.982\right)=\bar T_{melt}$.
(Recall that the neck is located at the midpoint of the wire 
$\bar y = \bar L_w/2$, see Figures \ref{rVpreserve} and \ref{Fig5}(a).)
\emph{Thus the critical values correspond to a wire failure.}
For nanowires and thin films, a melting temperature typically is significantly lower than the bulk melting temperature. 
The latter is 1337 K for gold. We adopt 950 K as the melting temperature for a nanowire of a radius 30-80 nm and length 100-600 nm 
\cite{WZZZS}. 
For such nanowire a thermodynamic radial solid core melting temperature 950 K also is predicted by the 
Gibbs-Thomson formula.
 
To determine the critical values, first the nonlinear algebraic equation $\bar T_w\left(\bar L_w/2;0.982\right) - 950\ \mbox{K}=0$ 
is solved iteratively by the Secant method, adjusting the iteration variable $\Delta \bar V$ until the equality is true. 
To accomplish this, BVP (\ref{Teq1_adim})-(\ref{Tsystem5}) is solved at each iteration at the instantaneous value of 
$\Delta \bar V$ (which enters the heat production magnitude $Q_0$) to 
determine the wire temperature profile $\bar T_w(y;0.982)$ and the needed value 
$\bar T_w\left(\bar L_w/2;0.982\right)$, which is compared to $950\ \mbox{K}$. Iteration is declared converged 
when a discrepancy is smaller than the input tolerance $10^{-3}-10^{-4}$, and the last computed value of $\Delta \bar V$ is the needed critical voltage
$\Delta \bar V_m$. Next we find
\begin{equation}
\bar J_m = \frac{\bar E_m}{\bar \rho_m}=\frac{\Delta \bar V_m}{\bar L_w \bar \rho_b^{(w)} \rho_w\left(0.018\right)},
\label{currdn}
\end{equation} 
using $\rho_w(r)$ defined by Eq. (\ref{rhow}).
(Eq. (\ref{currdn}) can be equivalently stated as $\bar J_m = \Delta \bar V_m/\bar L_w \bar \rho_b^{(w)} \mathcal{  R}_w(L_w/2;0.982)$.) 
The critical electromigration stress  $\bar \sigma ^{(w)}_m=\bar \sigma ^{(w)}\left(\bar L_w/2;0.982\right)$ 
is computed using Eq. (\ref{electrostress}), where $\Delta \bar V_m$ is substituted for $\Delta \bar V$ in $G$. 
The critical thermal stress 
$\bar \tau ^{(w)}_m=\bar \tau ^{(w)}\left(\bar L_w/2;0.982\right)$ is computed using Eq. (\ref{thermalstr}), where 
$\bar T_w\left(\bar L_w/2;0.982\right)=950$ K is substituted for $\bar T_w(y)$.
The critical total stress $\bar \Sigma_m =\bar \sigma ^{(w)}_m + \bar \tau ^{(w)}_m$. 

\begin{figure}[H]
\vspace{-0.2cm}
\centering
\includegraphics[width=5.75in]{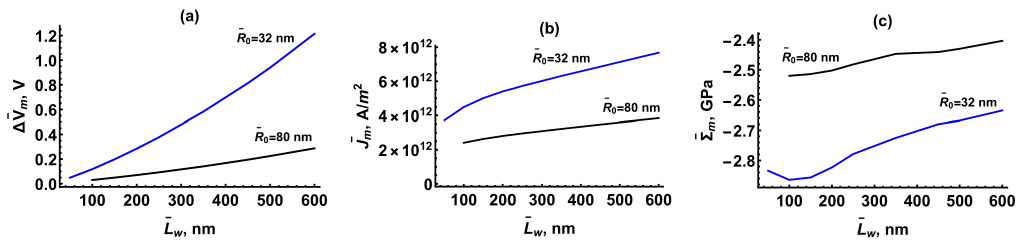}
\caption{(a): Critical applied voltage 
as the function of a wire length, for two wire radii (and correspondingly, for two values of the neck thicknesses, $0.018\times 32$ nm = 0.58 nm and $0.018\times 80$ nm = 1.44 nm).
(b), (c): corresponding critical current density and the critical total stress (the sum of the critical thermal and electromigration stresses).  $\bar d_s= 300$ nm, $\bar d_c= 20$ nm. 
}
\label{Fig6}
\end{figure}

Fig. \ref{Fig6} shows the critical quantities as functions of a wire length. All three quantities increase as length increases, 
which is expected. Mathematically, increasing $\bar L_w$ decreases the amplitude of the heat production term in Eq. (\ref{Teq1_adim}), 
$Q_0 \sim (\Delta \bar V/\bar L_w)^2$, thus larger applied voltage difference is required to compensate. Notice that 
$\Delta \bar V_m$ increases superlinearly for all wire lengths, while $\bar J_m$ increases 
superlinearly at the wire lengths less than 200 nm, and linearly, or nearly linearly, for larger wire lengths. $\bar \Sigma_m$ increases 
linearly at the wire lengths larger than 250 nm. 
Decreasing the wire radius $\bar R_0$ (and therefore decreasing the neck thickness) at $\bar L_w$ fixed, increases $\Delta \bar V_m$, $\bar J_m$, 
and $\bar \Sigma_m$, with larger increases for $\Delta \bar V_m$ and $\bar J_m$ occurring at larger wire lengths.
It is seen that thinner and longer wires can withstand larger applied voltage and current density, but thinner and shorter wires
are more resilient to a (compressive) stress build-up. One can therefore conjecture that for given radius there is optimal length, 
such that melting occurs when all three quantities are at a maximum values. Solving for such optimal length (or for optimal radius, 
if the length is given) would require a re-formulation of the model as optimization problem, which is beyond the scope of this paper. 
Power law fits to the data in Fig. \ref{Fig6} are shown in Appendix B.
%
%
%
%

%

\begin{figure}[H]
\vspace{-0.2cm}
\centering
\includegraphics[width=5.75in]{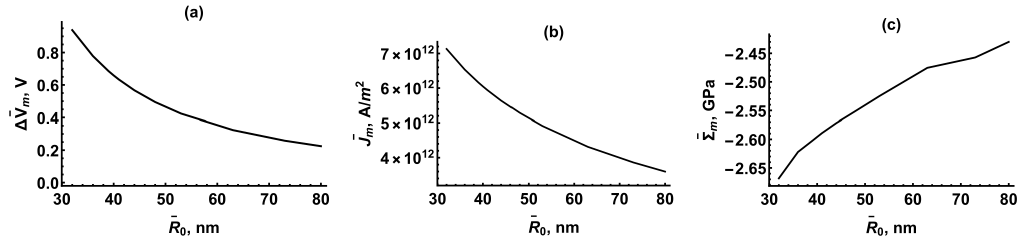}
\caption{(a): Critical applied voltage 
as the function of a 
wire radius. 
(b), (c): corresponding critical current density and the critical total stress.  $\bar L_w=500$ nm, $\bar d_s= 300$ nm, $\bar d_c= 20$ nm. 
}
\label{Fig7}
\end{figure}

Fig. \ref{Fig7} shows the critical quantities as functions of a wire radius $\bar R_0$ at fixed wire length $\bar L_w=500$ nm.
As we already noticed when Fig. \ref{Fig6} was discussed, decreasing a wire radius increases $\Delta \bar V_m$, $\bar J_m$, 
and $\bar \Sigma_m$. 
These trends are quantified by fitting power law functions (see Appendix B).
%
%
Guided by Fig. \ref{Fig6}, at smaller wire lengths we expect similar power law fits, but with smaller exponents of $\bar R_0$ 
in the fits for $\Delta \bar V_m$ and $\bar J_m$, and larger exponent in the fit for $\bar \Sigma_m$.

To rationalize the dependence of the critical quantities on $\bar R_0$, we notice that
decreasing $\bar R_0$ has the following effects: (i) increasing heat diffusion in the wire and in the contacts via increase of
the thermal diffusivities $D_T^{(w)}$ and  $D_T^{(c)}$; (ii) increasing heat losses from the wire into the substrate via increase of
$h_w^{(s)}$; (iii) decreasing heat production in the wire via decrease of $Q_0$; and (iv) increasing $\rho_w(0.018)$ 
and thus decreasing $\bar J_m$ (Eq. (\ref{currdn})). Note: Observe 
that $\rho_w$ increases when $\bar R_0$ decreases if the substitution $u\sim \bar R_0$ is introduced in the second integral in 
Eq. (\ref{Sum}), which makes $S(r)$ larger.
The sum of these effects is that larger applied voltage is needed to heat the wire to the melting temperature at smaller $\bar R_0$, 
see Figures \ref{Fig6} and \ref{Fig7}. Larger $\Delta \bar V_m$ 
means larger $\bar J_m$ 
via Eq. (\ref{currdn}), despite the opposing effect of larger $\rho_w(0.018)$. Also, since the electromigration stress 
$\bar \sigma_w$ is proportional to $\Delta \bar V$ via Eq. (\ref{electrostress}), the rise of $\Delta \bar V_m$ increases $\bar \Sigma_m$ as well. 

\begin{figure}[H]
\vspace{-0.2cm}
\centering
\includegraphics[width=5.75in]{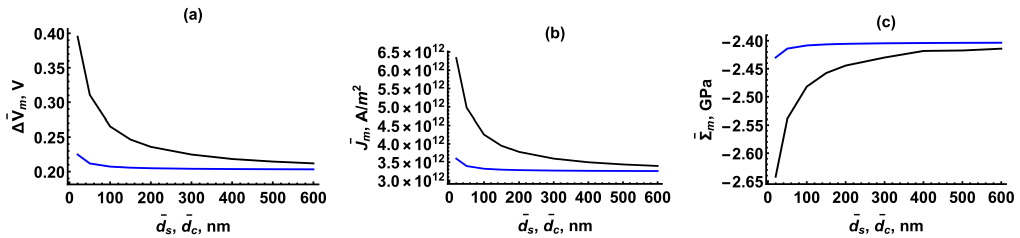}
\caption{(a): Critical applied voltage 
as the function
of the substrate thickness (black curve, the contact thickness $\bar d_c=20$ nm) and as the function
of the contact thickness (blue curve, the substrate thickness $\bar d_s=300$ nm).
(b), (c): corresponding critical current density and the critical total stress.  $\bar R_0= 80$ nm, 
$\bar L_w=500$ nm.
}
\label{Fig10}
\end{figure}

Lastly, Fig. \ref{Fig10} shows the critical quantities as functions of either the substrate thickness $\bar d_s$ or the contact thickness
$\bar d_c$. Decreasing $d_s$ or $d_c$ results in the increase of $\Delta \bar V_m$, $\bar J_m$, 
and $\bar \Sigma_m$. However, varying $d_s$ has larger impacts than varying $d_c$.  $\Delta \bar V_m$ and $\bar J_m$ increase with 
decreasing $d_s$ or $d_c$, since the latter has the effect of increasing  heat losses from the wire into
the substrate or from the contacts into the substrate via the increase of $h_w^{(s)}$ or $h_c^{(s)}$, thus larger applied voltages 
are necessary to heat the wire to the melting 
temperature. And again, since the electromigration stress $\bar \sigma_w$ is proportional to $\Delta \bar V$, the rise of 
$\Delta \bar V_m$ increases $\bar \Sigma_m$ as well.

\section{Comparison of the model and experiment}
\label{Comparison}

Critical current density as a function of a wire diameter (or, for a rectangular cross-section, as a function of a wire width) was
measured in \cite{ASF,HLBD}. 
These measurements show that $\bar J_m$ decreases in a qualitatively similar fashion to Fig. \ref{Fig7}(b) as 
the diameter or the width increase. 

For surface-deposited, cylindrical, polycrystalline gold nanowires, Aherne \textit{et al.} \cite{ASF} reported 
$\bar J_m=1.3\div 3.5\times 10^{12}$ A/m$^2$ 
for $\bar R_0=33\div 58.5$ nm and $\bar L_w>750$ nm, stating that there is weak dependence on $\bar L_w$ for $\bar L_w>700$ nm. 
For the same interval of $\bar R_0$ values, our Fig. \ref{Fig7}(b) shows that $\bar J_m=4.8\div 7.2\times 10^{12}$ A/m$^2$ at 
$\bar L_w=500$ nm. In another figure, Aherne \textit{et al.} show $\bar J_m=4.5\times 10^{12}$ A/m$^2$ at $\bar R_0=77$ nm and 
$\bar L_w\sim 1100$ nm. Our Fig. \ref{Fig7}(b) shows $\bar J_m=4\times 10^{12}$ A/m$^2$ at $\bar R_0=77$ nm and 
$\bar L_w= 500$ nm. Also, extrapolating the $\bar R_0=80$ nm curve in our Fig. \ref{Fig6}(b) to $\bar L_w\sim 1000$ nm gives 
$\bar J_m=4\div 4.5\times 10^{12}$ A/m$^2$. It is seen that despite small differences in the results, that can be attributed to 
polycrystallinity of nanowires in Aherne \textit{et al.} study, our model agrees with their experiment remarkably well.

For very long (length=2040 nm), surface-deposited, polycrystalline copper nanowires with a rectangular cross-section,  
Huang \textit{et al.} \cite{HLBD} reported $\bar J_m=1.25\div 1.6\times 10^{12}$ A/m$^2$ for the half-widths in the interval $45-170$ nm,
which are roughly comparable to the radii of a cylindrical nanowires. 
These values are smaller by a factor of three than our nearest (extrapolated) value $\bar J_m=4\div 4.5\times 10^{12}$ A/m$^2$. 
This should not be surprising, given the major differences in their experiment and our 
model setup. The bulk of the difference in the critical current density values may be attributed to the electric 
resistivity of polycrystalline nanowires, which is approximately 2.5 times larger than the one of monocrystalline wires \cite{HLBD}.

\section{Impacts of the specularity and melting temperature}

Electromigration nanowire failure depends on a multitude of physical parameters, whose exact values are complicated  
functions of a specific material system and experiment conditions. 
For instance, even when a wire/substrate contact area is small, the specularity parameter may be smaller than the 
adopted value 0.9 due to diffuse scattering at the 
wire/substrate interface. The melting temperature depends on the heating rate, surface premelting,  
defects, substrate condition, and environment, and thus it may be lower than the adopted thermodynamic value 950 K. 
Due to these uncertainties we conducted smaller-scale computations to clarify the impacts of smaller $\epsilon$ and $T_{melt}$ on the 
critical quantities.
For these computations we adopted fixed values of the geometry parameters, $\bar L_w=500$ nm, 
$\bar R_0= 32$ nm, $\bar d_s=300$ nm, and $\bar d_c=20$ nm.


\begin{itemize}

\item $\epsilon=0.45$ 

This resulted in the 6.2 times increase of the resistivity 
$\rho_w\left(0.018\right)$ and the 5\% decrease of the critical voltage $\Delta \bar V_m$ in 
Eq. (\ref{currdn}), leading to the corresponding decrease in the critical current density 
$\bar J_m$ from $7.13\times 10^{12}$ A/m$^2$ (Fig. \ref{Fig6}(b)) to $1.05\times 10^{12}$ A/m$^2$, and the increase of 
the total stress $\bar \Sigma_m$ from 2.67 GPa (Fig. \ref{Fig6}(c)) to $3.2$ GPa. The most significant difference is observed 
for $\bar J_m$.

\item $T_{melt}=500$ K

This resulted in the critical voltage $\Delta \bar V_m=0.72$ V 
(vs. 0.94 V in Fig. \ref{Fig6}(a)), $\bar J_m=5.47\times 10^{12}$ A/m$^2$ (vs. $7.13\times 10^{12}$ A/m$^2$ 
in Fig. \ref{Fig6}(b)), and $\bar \Sigma_m=1.07$ GPa (vs. 2.67 GPa in Fig. \ref{Fig6}(c)). 
The most significant difference is observed for $\bar \Sigma_m$.

\item $\epsilon=0.45$ and $T_{melt}=500$ K

This resulted in the critical voltage $\Delta \bar V_m=0.67$ V 
(vs. 0.94 V in Fig. \ref{Fig6}(a)), $\bar J_m=8.1\times 10^{11}$ A/m$^2$ (vs. $7.13\times 10^{12}$ A/m$^2$ 
in Fig. \ref{Fig6}(b)), and $\bar \Sigma_m=1.49$ GPa (vs. 2.67 GPa in Fig. \ref{Fig6}(c)). 
The most significant difference is observed for $\bar J_m$.

\end{itemize}

From these results one can conclude that decreasing $\epsilon$ or $T_{melt}$ produces the opposite effects on the 
critical total stress (increasing or decreasing $\bar \Sigma_m$, respectively), and the impact of decreasing 
$T_{melt}$ is stronger, since when both $\epsilon$ and $T_{melt}$ were decreased the critical total stress descreased. 
Also when both adjusted values are small 
 the resulting $\bar J_m$ is 
around 60\% smaller than the smallest value $\bar J_m=1.3\times 10^{12}$ A/m$^2$ from 
Aherne \textit{et al.} \cite{ASF}. 


Electrical resistivity dependence on temperature was accounted in the model via the factor 
$1+\bar \beta_w \left(\bar T_w(y)-\bar T_a\right)$ in the heat production term in Eq. (\ref{Teq1_adim}). 
(Dependence on $d$ is again omitted hereafter.)
Model formulation precludes placing this factor, with $\bar T_w(y)$ yet an unknown, in the integrand  
of $F(y)$ in Eq. (\ref{phi_sol}), since that would result in intractable integro-differential heat conduction 
equation. Further impacts of the factor $1+\bar \beta_w \left(\bar T_w(y)-\bar T_a\right)$  may be estimated by assuming 
$\bar T_w(y)=\bar T_{eff}$, which results in a
constant factor. Then $\bar \phi_w(y)$ and $\bar \sigma_w(y)$ given by Eqs. (\ref{phi_sol}) and (\ref{electrostress}) are not affected, 
since the constant factor cancels out. Thus the critical voltage and the critical electromigration stress
also are not directly affected.  $J_w$ in Eq. (\ref{currentDens}) is divided by the constant factor, leading to the division 
also in Eq. (\ref{currdn}) that defines the critical current density. On the other hand, the heat production term in Eq. (\ref{Teq1_adim})
needs division by $\left(1+\bar \beta_w \left(\bar T_{eff}-\bar T_a\right)\right)^2$, which impacts the critical 
quantities via the iterative solution as discussed in Sec. \ref{Results}. We chose $T_{eff}=\bar T_{melt}$
and again computed the critical quantities at $\bar L_w=500$ nm, 
$\bar R_0= 32$ nm, $\bar d_s=300$ nm, and $\bar d_c=20$ nm. At $\epsilon=0.9$ and $\bar T_{melt}=950$ K this resulted 
in the critical voltage $\Delta \bar V_m=1.38$ V 
(vs. 0.94 V in Fig. \ref{Fig6}(a)), $\bar J_m=4.98\times 10^{12}$ A/m$^2$ (vs. $7.13\times 10^{12}$ A/m$^2$ 
in Fig. \ref{Fig6}(b)), and $\bar \Sigma_m=2.93$ GPa (vs. 2.67 GPa in Fig. \ref{Fig6}(c)). 
These differences are minor.
At $\epsilon=0.45$ and $T_{melt}=500$ K the critical quantities become $\Delta \bar V_m=0.66$ V, 
$\bar J_m=7.82\times 10^{12}$ A/m$^2$, and $\bar \Sigma_m=1.07$ GPa. 
The most significant difference is observed for $\bar \Sigma_m$.
The latter $\bar J_m$ value still shows a good order of magnitude agreement with the measured $\bar J_m$ in 
Ref. \cite{ASF}.

\section{Conclusions}
\label{Summary}

We presented a continuum model of a single-crystal nanowire failure by electromigration, that 
incorporates the dependence of a thermal conductivity and electrical resistivity on a wire diameter. 
We considered a single, static pinching deformation of a wire with a controlled depth. 
Via this deformation the diameter dependent properties alter the temperature of a wire and the electric and stress 
fields within a wire, which impacts the failure applied voltage, current density, and stress.
We performed the detailed parametric study of these quantities as functions of a neck thickness, a wire radius and length, 
and a substrate or an electrical contacts thickness.
Present formulation
is in sync with prior studies  on modeling thermal states of electromigrated wires and films
\cite{KSL,HJFSS,WC,WHN,WB,Durkan} and is best understood as the 
extension of these efforts into consideration of the diameter-dependent effects previously unexplored. 
Quantitative match of the model results to the results from the third-party experiments was found. 
Model's flexibility in its treatment of the necks and in accommodating variants of heat conduction equations, and its independence on a 
specialized fitting procedures may be used to expand the model's predictive capacity. 

Despite that the predictions primarily represent an ideal single-crystal cylindrical case, 
polycrystallinity may be accounted for via the inclusion of a cumulative effect of the grain boundaries on 
thermal conductivity, for instance, by adapting the recent model \cite{BA} to the presented setting. This would allow
to introduce the effective thermal conductivity (and via a reciprocal nature of Wiedemann-Franz law, also the effective 
electrical resisitivity) of a polycrystal nanowire in terms of grain size, grain and grain boundary conductivities, 
and grain boundary width. 
Adaptation of the model to a wire with a rectangular cross-section may be carried out by considering a thermal 
conductance in the Boltzmann's transport equation framework \cite{JBT}. Although these solutions in the case of 
elastic or partially 
diffuse scattering are cumbersome and difficult to evaluate \cite{LSC,L,JBT}, in the case of 
fully diffuse scattering they are fairly simple \cite{JBT}. 
Strengths of a thermal and electrical conductance also depend on crystallographic orientation \cite{ZC}.
In the first approximation a scaling factor may be used to account for various wire orientations on a substrate.

\begin{table}[!ht]
\centering
{\scriptsize 
\begin{tabular}
{|c|c|}

\hline
				 
			\rule[-2mm]{0mm}{6mm} \textbf{Physical parameter} & \textbf{Value}	 \\
			\hline
                        \hline
				\rule[-2mm]{0mm}{6mm}  Electron mean free path, $\bar \lambda$ & 40 nm \\
				\hline
				\rule[-2mm]{0mm}{6mm}   Wire bulk thermal conductivity, $\bar k_b^{(w)}$ & 315 W/(m K)  \\
				\hline
				\rule[-2mm]{0mm}{6mm}   Wire bulk electric resistivity, $\bar \rho_b^{(w)}$ & 2.33$\times 10^{-8}$ $\Omega$ m  \\
				\hline
				\rule[-2mm]{0mm}{6mm}   Specularity, $\epsilon$ & 0.9  \\
				\hline
			\rule[-2mm]{0mm}{6mm} Substrate bulk thermal conductivity, $\bar k_b^{(s)}$ & 0.55 W/(m K) \\
			\hline
			\rule[-2mm]{0mm}{6mm} Contact bulk thermal conductivity, $\bar k_b^{(c)}$ & 398 W/(m K) \\
			\hline
			\rule[-2mm]{0mm}{6mm} Wire specific heat capacity, $\bar c_w$ & 130 J/(kg K)\\
			\hline
			\rule[-2mm]{0mm}{6mm} Contact specific heat capacity, $\bar c_c$ & 390 J/(kg K) \\
			\hline
			\rule[-2mm]{0mm}{6mm} Wire mass density, $\bar \chi_w$ & 19.3$\times 10^3$ kg/m$^3$   \\
			\hline
			\rule[-2mm]{0mm}{6mm} Contact mass density, $\bar \chi_c$ & 8.94$\times 10^3$ kg/m$^3$  \\
			\hline
			\rule[-2mm]{0mm}{6mm} Effective charge, $\bar q$ & $6.4\times 10^{-19}$ C   \\
			\hline
			\rule[-2mm]{0mm}{6mm} Wire atomic volume, $\bar \omega_w$   & $1.7\times 10^{-29}$ m$^3$  \\
			\hline
			\rule[-2mm]{0mm}{6mm} Wire Young's modulus, $\bar B_w$   & 78 GPa  \\
			\hline
			\rule[-2mm]{0mm}{6mm} Wire temperature coefficient of electric resistivity, $\bar \beta_w$   & $3.4\times 10^{-3}$ K$^{-1}$  \\
			\hline
			\rule[-2mm]{0mm}{6mm} Difference in the thermal expansion coefficients (wire/substrate), $\bar \alpha_{ws}$   & $1.4\times 10^{-5}$ K$^{-1}$  \\
			\hline
\end{tabular}}
\caption[\quad Parameters]{Physical parameters for a gold wire, copper contacts, and SiO$_2$ substrate at $\bar T_a=300$ K.
}
\label{T1}
\end{table}

\appendix

\section{Pre-pinchoff wire morphology}
\label{PGeom}

\begin{figure}[H]
\vspace{-0.2cm}
\centering
\includegraphics[width=3.0in]{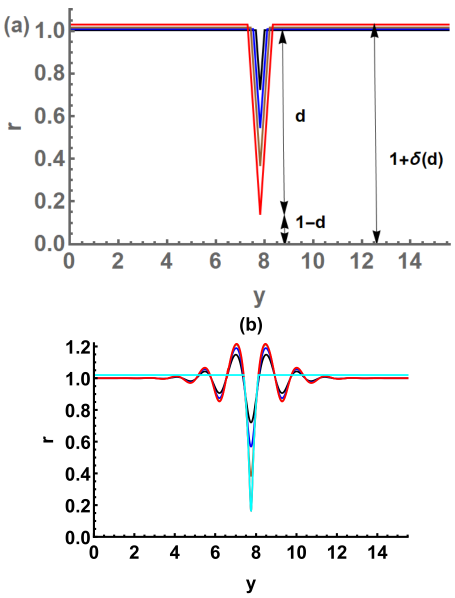}
\caption{(a) Example model slit profiles. Black, blue, brown, red lines: $d=0.27,\ 0.44,\ 0.61,\ 0.85$, respectively. 
$\bar R_0 = 32$ nm, $\bar L_w=500$ nm. (b) Evolving wire surface profiles computed using a surface evolution PDE (black, blue, brown, red lines)
and the model slit profile (cyan line). 
}
\label{Fig2}
\end{figure}

The axially symmetric pre-pinchoff wire morphology is modeled by a volume conserving triangular shaped ``slit" $r(y;d)$ of a variable 
depth $0<d< 1$, that extends from the wire surface  
down to a substrate $r=0$, and nearly touches the latter when $d\lesssim 1$, see Fig. \ref{Fig2}(a) \cite{MyIntlJpaper}. 
$1-d$ is the neck thickness. 
The slit is positioned at the center of a wire at $y=L_w/2$ and it is symmetric with respect to that line. 
\begin{equation}
r(y;d)=\left\{
\begin{array}{ccc}
1+d+\frac{1}{2}\left(\alpha L_w-\sqrt{\alpha L_w\left(4d+\alpha L_w\right)}\right)\equiv 1+\delta(d), & 0\leq y \leq \frac{L_w}{2\sqrt{1+4d/\alpha L_w}}  \\
1+d+\frac{1}{2}\alpha L_w-\left(\frac{4d}{L_w}+\alpha\right)y, &  \frac{L_w}{2\sqrt{1+4d/\alpha L_w}} \leq y \leq \frac{L_w}{2}\\
1-3d-\frac{1}{2}\alpha L_w+\left(\frac{4d}{L_w}+\alpha\right)y, & \frac{L_w}{2} \leq y \leq L_w \left(1-\frac{1}{2\sqrt{1+4d/\alpha L_w}}\right) \\
1+d+\frac{1}{2}\left(\alpha L_w-\sqrt{\alpha L_w\left(4d+\alpha L_w\right)}\right)\equiv 1+\delta(d), & L_w \left(1-\frac{1}{2\sqrt{1+4d/\alpha L_w}}\right) \leq y \leq L_w
\end{array}
\right.
\label{rVpreserve}
\end{equation}

In Eq. (\ref{rVpreserve}) $r(y;0)=1$ for $0\le y\le L_w$, thus without a slit a wire is cylindrical with a constant 
radius along the entire length, i.e. as deposited.
Due to a volume conservation a deeper slit (larger $d$) means a thicker wire away from the slit. That thickness is $1+\delta(d)$, where 
$\delta(d)=d+\frac{1}{2}\left(\alpha L_w-\sqrt{\alpha L_w\left(4d+\alpha L_w\right)}\right)$. Notice that $\delta(0)=0$  
and $\delta>0$ at $d>0$.
$\pm(4d/L_w+\alpha)$ in the second and third lines of Eq. (\ref{rVpreserve}) is the slope of the right (left) wall of a slit, where the positive parameter 
$\alpha$ controls the slope. $d$ will take on a handful of 
values between zero and one, and we fix $\alpha=1.5$, which implies narrow slits for the range of a wire lengths and radii that we consider.  
$d_{max}=0.982$ is the maximum $d$ value used in the study, thus the smallest neck thickness $r_{min}=1-d_{max}= 0.018$, which translates 
to the physical neck thickness $0.018 \bar R_0$. For the smallest wire radius $\bar R_0=32$ nm used in the study, this  
equals 0.58 nm, i.e. approximately four radii of a gold atom.

As defined by Eq. (\ref{rVpreserve}), the slit profile is piecewise linear. The actual implementation uses a cubic spline smoothing 
of this profile, ensuring a twice continuously differentiable function of $y$. This also guarantees a smooth slit tip, 
i.e. a small radius of curvature there, which mimics a real wire deformation. The latter is necessarily smooth at small scales 
due to finite atom size. Profiles of the thermal conductivity 
$\mathcal{  K}_w(y;d)$ and the electrical resistivity $\mathcal{  R}_w(y;d)$ are also twice continuously differentiable in $y$, 
since they result from a fit to a smooth slit profile. This degree of smoothness is required for well-posedness of a 
second-order differential equations containing these quantities.

For comparison with the model slit morphology, Fig. \ref{Fig2}(b) shows wire morphologies computed using a surface evolution 
PDE that assumes surface diffusion as the driving force for morphological evolution \cite{CFM,BBW}. The computation was performed on 
the interval having the length of ten most dangerous wavelengths from the linear stability analysis, with zero flux boundary 
conditions, and the initial condition that is a small-amplitude, narrow Gaussian deformation of $r=1$ base state.  
The model slit morphology averages out the small-amplitude surface ripples on either side of the surface spike, 
as is shown by the cyan curve.
Discarding these ripples has a tiny effect on the rise of the neck temperature. The reason is clear from Figure \ref{Fig3}, that shows 
that for large $r$ values the $\bar k_w(r)$ and $\bar \rho_w(r)$ curves are nearly flat.  
Having no disadvantages for the purpose of thermal modeling, the model slit morphology has significant advantages. 
First, it enables precise control of the neck thickness, which is desired for quantitative assessment. 
Second, it eliminates the numerical accuracy issues associated with computed profiles and also eliminates quite significant 
computational time. 
Third, it makes possible the derivation and computation of transparent semi-analytical solutions for 
major characteristics of electromigration neck failure.
It should be also noted that the molecular dynamics and kinetic Monte-Carlo simulations \cite{DCRMS,GP} 
show a pre-pinchoff profiles that resemble more the slit profile than the profiles computed using a surface evolution PDE.

\section{Various fits to data}
\label{Fits}

Curves in Figures \ref{Fig3}(a,b) are accurately fitted with equations 
\begin{eqnarray}
\bar k_w(r)&\approx& 189.48 \arctan{(12.27 r)}\; \mbox{W/(m K)},\quad 0.011\le r\le 1 \label{ft1}\\
\bar \rho_w(r)&\approx& 4.27\times 10^{-8}/\arctan{(22.18 r)}\; \Omega\ \mbox{m},\quad 0.018\le r\le 1. \label{ft2}
\end{eqnarray} 

Power law fits to the curves in Fig. \ref{Fig6} are: 
\begin{eqnarray} 
\bar R_0 &=& 32 \mbox{nm}:\nonumber\\
\Delta \bar V_m &\approx& 0.00025 \bar L_w^{1.3266}\ \mbox{V},\\ 
\bar J_m &\approx& 4.30054 \times 10^{12} + 5.66097 \times 10^9 \bar L_w\ \mbox{A}/\mbox{m}^2,\\
\bar \Sigma_m &\approx& -2.8728 + 0.00041 \bar L_w\ \mbox{GPa}; 
\end{eqnarray}
\begin{eqnarray} 
\bar R_0 &=& 80 \mbox{nm}:\nonumber\\
\Delta \bar V_m &\approx& 0.0000748 \bar L_w^{1.2892}\ \mbox{V},\\ 
\bar J_m &\approx& 2.3155\times 10^{12} + 2.56102\times 10^9 \bar L_w\ \mbox{A}/\mbox{m}^2,\\
\bar \Sigma_m &\approx& -2.5289 + 0.0002 \bar L_w\ \mbox{GPa}. 
\end{eqnarray}
For $\bar J_m$ and $\bar \Sigma_m$ only the 
linear segments of the curves are fitted, since there is insufficient data at small wire lengths due to numerical instability.

Power law fits to the curves in Fig. \ref{Fig7} are:
\begin{equation} 
\Delta \bar V_m\approx \frac{215.219}{\bar R_0^{1.56895}}\ \mbox{V},\quad 
\bar J_m \approx \frac{9.40232\times 10^{13}}{\bar R_0^{0.74385}}\ \mbox{A}/\mbox{m}^2,\quad
\bar \Sigma_m \approx \frac{-3.73847}{\bar R_0^{0.09864}}\ \mbox{GPa},\quad 32\ \mbox{nm} \le \bar R_0 \le 80\ \mbox{nm}. 
\end{equation}

\bigskip
\noindent
Funding: Funding was not received for this work.

\end{document}